\pdfoutput=1
\documentclass[11pt]{article}
\usepackage[T1]{fontenc}
\usepackage{lmodern}
\usepackage[margin=1in]{geometry}
\usepackage{amsmath,amssymb}
\usepackage{graphicx}
\usepackage{booktabs}
\usepackage{caption}
\usepackage[authoryear,round]{natbib}
\usepackage{microtype}
\usepackage{xcolor}
\usepackage[hidelinks]{hyperref}
\usepackage{url}
\IfFileExists{xurl.sty}{\usepackage{xurl}}{}
\usepackage{setspace}
\newcommand{\ct}[1]{\texttt{#1}}
\newcommand{\KA}{\mathcal{K}}
\newcommand{\KC}{\mathbb{K}}

\newcommand{\pEtwoCtwo}{\ensuremath{1.2\times10^{-4}}}
\newcommand{\pEtwoCtwoCI}{\ensuremath{[8.6\times10^{-5},\ 1.8\times10^{-4}]}}
\newcommand{\pEtwoCtwoCfour}{\ensuremath{5.3\times10^{-5}}}

\newcommand{\nEtwo}{243{,}591}

\newcommand{\pEthreeCtwo}{\ensuremath{2.6\times10^{-4}}}

\newcommand{\nWebEight}{29{,}853}

\newcommand{\nWebAny}{227{,}485}

\newcommand{\pAvgDeletion}{\ensuremath{1.3\times10^{-4}}}
\newcommand{\pLeight}{\ensuremath{6.0\times10^{-4}}}

\newcommand{\webCtwoHitsAll}{59}
\newcommand{\pEtwoCfive}{\ensuremath{8.2\times10^{-6}}}

\newcommand{\pEtwoCfiveCI}{\ensuremath{[2.3\times10^{-6},\ 3.0\times10^{-5}]}}
\newcommand{\agreeCfive}{91}

\newcommand{\dwylCfiveRate}{\ensuremath{1.2\times10^{-5}}}
\newcommand{\LRCtwo}{\ensuremath{8.1\times10^{3}}}

\newcommand{\LRCfive}{\ensuremath{1.2\times10^{5}}}
\newcommand{\LRCfiveTauTwo}{\ensuremath{1.2\times10^{3}}}
\newcommand{\LRCfiveTauThree}{\ensuremath{1.2\times10^{2}}}
\newcommand{\pkRawTail}{TPNQJHFCDZDHIU}
\newcommand{\pkRevKeys}{230{,}153}
\newcommand{\pkLRuniform}{6.7}
\newcommand{\pkLRlayout}{1.0}
\newcommand{\pkLRhap}{0.45}
\newcommand{\pkLRlayhap}{0.045}
\newcommand{\pkRestoredReading}{TO WENT THIRD CDS WU}
\newcommand{\pkRestoredScore}{\ensuremath{-18.7}}
\newcommand{\pkUobs}{\ensuremath{-11.25}}
\newcommand{\pkUobsPer}{\ensuremath{-0.75}}
\newcommand{\pkNE}{\ensuremath{2.1\times10^{9}}}
\newcommand{\pkSizeRUG}{\ensuremath{5.7\times10^{6}}}
\newcommand{\pkSizeTwentySix}{\ensuremath{6.0\times10^{8}}}
\newcommand{\pkERUG}{\ensuremath{7.1\times10^{-6}}}
\newcommand{\pkETwentySix}{\ensuremath{7.5\times10^{-4}}}
\newcommand{\pkScanBestElse}{\ensuremath{-13.1}}
\newcommand{\pkTauK}{\ensuremath{0.036}}
\newcommand{\pkTauCoord}{\ensuremath{7.5\times10^{-3}}}
\newcommand{\pkQformsRUG}{\ensuremath{7.7\times10^{-6}}}
\newcommand{\pkQformsTwentySix}{\ensuremath{1.9\times10^{-3}}}
\newcommand{\pkCalC}{3.2}
\newcommand{\pkCalCup}{6.9}
\newcommand{\pkCalT}{\ensuremath{-12}}
\newcommand{\pkCalK}{6}
\newcommand{\pkCalN}{52{,}000}
\newcommand{\pkQgenerous}{\ensuremath{8.1\times10^{-7}}}

\newcommand{\pkQcentral}{\ensuremath{2.0\times10^{-4}}}

\newcommand{\pkJointLRcentral}{\ensuremath{6\times10^{4}}}
\newcommand{\pkJointPostcentral}{0.983}
\newcommand{\pkPtwocentral}{\ensuremath{1.3\times10^{-7}}}
\newcommand{\pkQsceptical}{\ensuremath{0.10}}

\newcommand{\pkJointLRsceptical}{\ensuremath{3\times10^{-3}}}

\newcommand{\pkQanyletters}{\ensuremath{0.047}}

\newcommand{\pkJointLRanyletters}{\ensuremath{1}}

\newcommand{\pkJointLRrho}{\ensuremath{6\times10^{3}}}

\newcommand{\pkJointLRupcal}{\ensuremath{1\times10^{4}}}

\newcommand{\ctlPerFifteenKOne}{\ensuremath{-1.16}}

\newcommand{\ctlPerFifteenKTwo}{\ensuremath{-0.99}}

\newcommand{\ctlPerFifteenPK}{\ensuremath{-0.70}}
\newcommand{\ctlEtenPass}{0}
\newcommand{\ctlEtenExp}{0.75}

\newcommand{\ctlNoEditExpKOne}{0.46}

\newcommand{\ctlNoEditExpKTwo}{0.70}

\newcommand{\ctlNoEditExpPK}{0.04}

\title{The K2 Mystery on KRYPTOS}
\author{Sam Blake\thanks{Email: \texttt{samuel.thomas.blake@gmail.com}}}
\date{}

\begin{document}
\maketitle

\begin{abstract}
For eight years the accepted solution of K2, the second section of Jim Sanborn's sculpture \emph{Kryptos}, ended
\ct{\ldots WEST ID BY ROWS}. In 2006 Sanborn revealed that a letter had been omitted from the sculpture; restoring it
gives \ct{\ldots WEST X LAYER TWO}. Sanborn called the second reading ``sheer chance''. Jim Gillogly judged it
``extremely unlikely'' to be chance and suggested that the keyword ABSCISSA had been chosen by a computer-aided
``reverse dictionary attack''. Using pre-registered criteria for English calibrated on \ct{IDBYROWS}, we find that a
chance reading this good has probability \pEtwoCtwo{} on lexical grounds and \pEtwoCfive{} when grammaticality is
required. A search of Webster's Second International finds ABSCISSA as the first and only key that gives a grammatical
second reading. This priority carries almost no evidential weight, and once ABSCISSA's thematic aptness is allowed for,
K2 alone favours design by a likelihood ratio of only $10^2$--$10^3$. We then examine the 1988 \emph{Kryptos} model
(``Pre-K''), Sanborn's only other solved polyalphabetic cipher apart from K1. It too lacks a letter near its end, and
its defective tail reads \ct{TWENTY SECONDS WE}, an echo of K2, under a key made of runs of its own key letters R and
G. Such a reading has a calibrated chance probability of about \pkQcentral, and the same search finds nothing
comparable in K1 or K2. \textbf{Our verdict is that the two alternative endings are more probably by design than by
chance.} Taken together, the two ciphers give a likelihood ratio of about \pkJointLRcentral{} and a posterior
probability of design of \pkJointPostcentral{} under a sceptical prior of $10^{-3}$. The verdict rests on restricting
the model's key to its own letters; if any letters are allowed, the question is undecided.
\end{abstract}


\section{Introduction}

\emph{Kryptos}, the sculpture by Jim Sanborn dedicated at the Central Intelligence Agency's headquarters in Langley,
Virginia, on 3 November 1990 \citep{CIA_KryptosPage}, carries 865 enciphered characters in four sections, K1--K4.
Sanborn was taught the cipher systems by Ed Scheidt, a former chairman of the CIA's Cryptographic Center
\citep{Markoff1999,Dunin_KryptosFAQ,Zetter2005Questions}. The first three sections were read independently by an NSA
team in 1992--93 \citep{Zetter2013NSA}, by the CIA analyst David Stein in 1998 \citep{Stein1999} and by Jim Gillogly in
1999 \citep{Markoff1999,Gillogly1999Cypherpunks}. K4 resisted public solution for 35 years. In 2025 its plaintext
was found among Sanborn's papers at the Smithsonian Institution and the archive was sold at auction; the plaintext has
not been published \citep{Basilio2025,AP2025Auction,RRAuction2025Lot}.

This paper concerns one small, strange feature of K2. All three early solutions agreed that K2 ends with a pair of
geographic coordinates followed by \ct{ID BY ROWS}. In April 2006 Sanborn announced that this was wrong. A character had
been left off the sculpture, and the intended ending was \ct{X LAYER TWO} \citep{KryptosGroup2006,Block2006NPR}.
Because K2 is a periodic polyalphabetic cipher, dropping one ciphertext letter shifts the key alignment of everything
after it. The surprise is that the misaligned text, which ``should'' have been gibberish, happens to be readable
English. Sanborn himself said he was ``astounded \ldots{} by sheer chance'' \citep{KryptosGroup2006}. Gillogly, the
first to publish a full solution of K1--K3, was not persuaded:

\begin{quote}
I feel that having it decrypt two ways producing by chance perfectly grammatical English (both versions obscure, of
course) is extremely unlikely. I think it's more likely that Scheidt put that secondary meaning in by a judicious
selection of the keyword. In favor of this hypothesis, I point out that ABSCISSA is fairly close to the beginning of
the dictionary. It would be quite possible to write a program to cycle through a dictionary in a reverse dictionary
attack, testing that part of the decrypted plaintext to see whether it could have the secondary meaning with each
potential keyword. \citep{Gillogly2013Response}
\end{quote}

\noindent Gillogly linked the idea to Scheidt's interest in duress ciphers, ``multi-layered ciphers for which you can
give up a key to the enemy that produces credible plaintext without giving up the farm''. He asked whether a
decrypted K4 might also need ``adding a letter like the X of K2'' \citep{Gillogly2013Response}.

Gillogly's remark contains two testable claims: (i) a chance double reading is very improbable; (ii) the position of
ABSCISSA near the start of the dictionary is evidence of a dictionary search. The remark has been widely repeated, but
to our knowledge neither claim has been quantified. Here we do so, with the experimental design, the definition of
``English'' and the null models fixed in a written protocol before the main experiments were run, and with every later
amendment recorded. Our contributions are:
\begin{enumerate}
\item an exact description of the misalignment as a position-dependent shift in the KRYPTOS alphabet, showing that
two of the eight letters of \ct{LAYERTWO} survive unchanged and two more move by a single place
(Section~\ref{sec:mechanics});
\item operational, reproducible criteria for ``an English phrase'', calibrated so that \ct{IDBYROWS} is the threshold
(Section~\ref{sec:english});
\item estimates of the chance probability under several null models (Sections~\ref{sec:experiments}
and~\ref{sec:results});
\item a direct test of the reverse-dictionary hypothesis over three dictionaries, and a Bayesian assessment of chance
versus design that includes the thematic aptness of the keyword (Section~\ref{sec:design}).
\end{enumerate}
Finally (Section~\ref{sec:prek}), we extend the analysis to the cipher on the 1988 \emph{Kryptos} model
\citep{Schmeh2015Model}. That cipher also has a missing letter near its end, and its defective tail admits a second reading
first noticed by Jim Melichar \citep{Melichar2026}. We ask whether that omission and that reading arise by chance, and what
the two cases imply together (Section~\ref{sec:combined}).
We also record the documentary evidence from Sanborn's worksheets: the encipherment was carried out by hand, but the
worksheets cannot tell us how the keyword ABSCISSA was arrived at, and that step could have involved a computer.

\paragraph{Main finding.} \emph{Were the alternative endings designed or produced by chance?} Our answer is that
design is the more probable explanation, but only when the two ciphers are taken together. For K2 alone the
coincidence is rare (about $10^{-5}$), yet once ABSCISSA's thematic aptness is allowed for, the evidence is too weak to
overturn Sanborn's account under a sceptical prior: the probability of design is 0.1--0.5. The model's
\ct{TWENTY SECONDS WE} reading, which has no counterpart in K1 or K2, raises the joint probability of design to
\pkJointPostcentral. That figure holds only if the model's key is restricted to runs of its own key letters, as in
the search that found it (Section~\ref{sec:combined}).

\section{Historical background}\label{sec:history}

\subsection{The K2 cipher}
K2 is a periodic polyalphabetic substitution of the type the American Cryptogram Association calls Quagmire~III: a
Vigen\`ere tableau whose rows are cyclic shifts of the keyed alphabet
\[
\KA = \texttt{KRYPTOSABCDEFGHIJLMNQUVWXZ},
\]
used for both plaintext and ciphertext, with the indicator key ABSCISSA
\citep{KryptosGroup2006,Gillogly1999Cypherpunks}. Writing $\iota(\cdot)$ for the position of a letter in $\KA$
(\ct{K}$\,\mapsto0$, \ct{R}$\,\mapsto1$, \ldots), plaintext $p_i$ under key letter $k_i$ is enciphered as
\begin{equation}\label{eq:enc}
c_i = \KA\big[\,\iota(p_i)+\iota(k_i) \bmod 26\,\big],\qquad k_i = \text{ABSCISSA}[\,i \bmod 8\,].
\end{equation}
The corrected K2 has 370 letters. It ends
\[
\ldots\ \ct{FORTYFOURSECONDSWEST\,X\,LAYERTWO},
\]
with the sentence-separator \ct{X} at index 361 (counting from zero) and \ct{LAYERTWO} at indices 362--369.

\subsection{``ID BY ROWS''}
The NSA team that read K1--K3 in 1992--93 \citep{Zetter2013NSA,NSA_KryptosSummary}, David Stein in 1998
\citep{Stein1999} and Jim Gillogly in 1999 all read the ending as \ct{ID BY ROWS}. Gillogly's announcement on the
cypherpunks list gives ``\ldots{} seventy seven degrees eight minutes forty four seconds west. ID by rows.''
\citep{Gillogly1999Cypherpunks}. The phrase was treated as a plausible instruction (``identify by rows''), and the
NSA's later retrospective called it ``a stumper'' \citep{NSA_KryptosSummary}. Sanborn, hearing Stein read it out in
1998, assumed it was ``some crypto jargon about decryption technique'' rather than claimed plaintext
\citep{KryptosGroup2006}.

On 11 October 2005 Monet (Nicole) Friedrich of the Kryptos Group noticed that decrypting with the rotated key BSCISSAA
turns the ending into \ct{PLAYERTWO}. Other members suggested that the intended text might be \ct{LAYER TWO}, ``since
that lines up better'' \citep{Dunin_KryptosTimeline}. The observation was left open as possibly ``just a random
coincidence''.

\subsection{The 2006 correction}
On 19 April 2006, apparently prompted by seeing \ct{ID BY ROWS} printed as the answer in Elonka Dunin's book
\citep{Dunin2006Mammoth}, Sanborn told the Kryptos Group: ``No, that last part is wrong.'' A character was missing
from the sculpture. With the missing character, he had expected the passage ``would have come out to be an
unintelligible scramble'' \citep{KryptosGroup2006}. The Group found that inserting a ciphertext \ct{S} nine positions
from the end restores the key phase and yields \ct{WEST X LAYER TWO}, which Sanborn confirmed. On NPR two days later
Sanborn explained that he had dropped the \ct{X} (which stands for a full stop throughout K1--K3) for visual reasons, to
balance the length of a line on the copper: ``there were some things I chose to leave out, and I did leave an X out''
\citep{Block2006NPR}. The NSA retrospective records the same ``aesthetic reasons'' \citep{NSA_KryptosSummary}.

\subsection{Gillogly's hypothesis and why it matters}
Gillogly's 2013 letter, quoted in the introduction, recasts the episode as possible deliberate design: a keyword chosen
(perhaps by Scheidt) so that dropping one letter yields a second, credible plaintext, in the spirit of a duress
cipher. If true, this would be our clearest evidence that the Kryptos designers used computer search in constructing
the puzzle. It would also suggest that K4 might contain deliberate layering of a similar kind. If false, the episode is
a reminder of how readily short strings acquire meaning. In either case the question is a quantitative one, and the
inputs needed to answer it (the cipher, the key, the plaintext and large English corpora) are all available.

\section{The worksheets: hand encipherment, undocumented keyword}\label{sec:worksheets}

\begin{figure}[t]
\centering
\includegraphics[width=\textwidth]{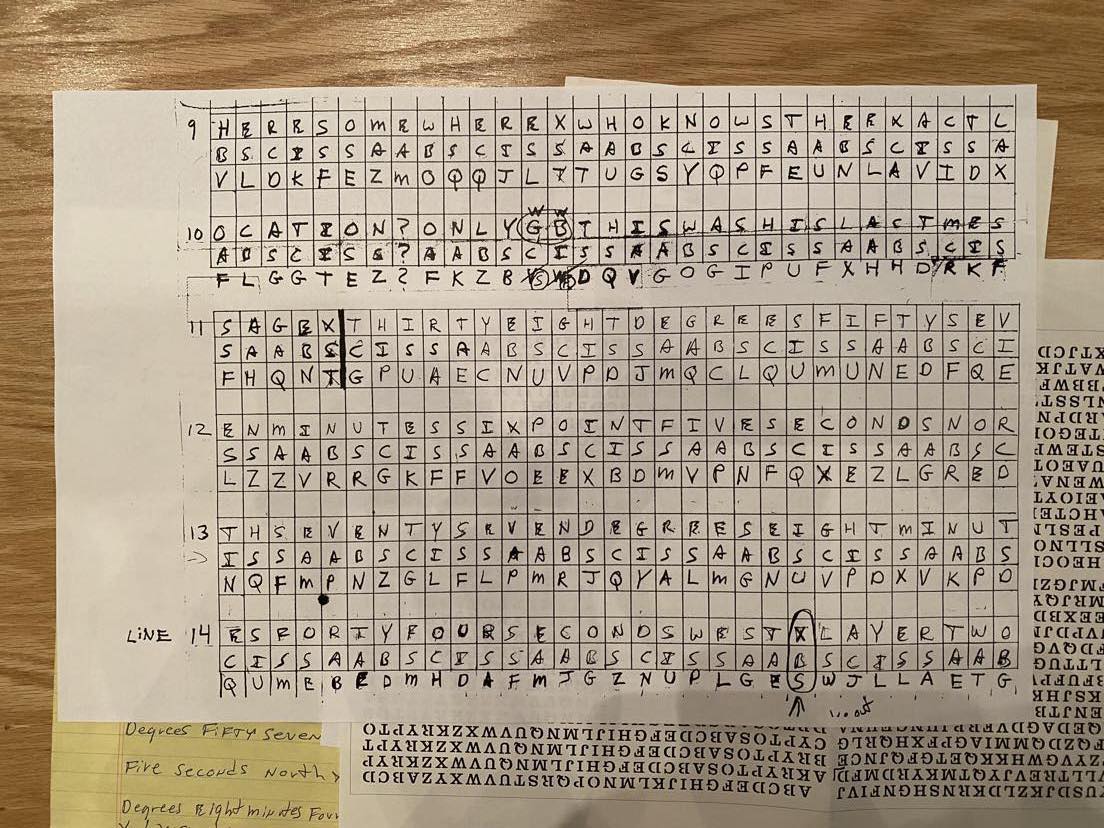}
\caption{Sanborn's K2 worksheet, lines 9--14 (plaintext, key ABSCISSA, ciphertext). In line~14 the plaintext \ct{X} of
\ct{WEST X LAYER TWO}, its key letter \ct{B} and its ciphertext \ct{S} are circled; this \ct{S} is the letter omitted
from the sculpture. The letter-by-letter layout and corrections are those of a hand encipherment. Photograph: David
Oranchak (2023).}
\label{fig:worksheet}
\end{figure}

Sanborn has released images of some of his working charts. The K2 sheet published with the 2010 BERLIN clue shows the
first six of K2's twelve worksheet lines, each a triple of plaintext, repeated key and ciphertext written by hand in a
ruled grid \citep{Schwartz2010,Kryptools_Sheets}. Figure~\ref{fig:worksheet} shows a 2023 photograph by David Oranchak of
the continuation sheet, lines 9--14, which includes the ending at issue. In line~14 the plaintext \ct{X}, its key
letter \ct{B} and the resulting ciphertext \ct{S} are circled, and an arrow marks the ciphertext \ct{S}. This is exactly
the letter that is absent from the sculpture. It agrees with Eq.~\eqref{eq:enc}: index $361 \equiv 1 \pmod 8$ takes key
letter \ct{B}, and $\KA[\iota(\ct{X})+\iota(\ct{B})] = \KA[24+8 \bmod 26] = \KA[6] = \ct{S}$.

The worksheets settle one point and leave another open. The \emph{encipherment} was clearly done by hand: each key
letter is written beneath its plaintext letter, there are hand corrections (e.g.\ line~10), and the ciphertext row is
filled in letter by letter, as one would expect when working from a tableau. This agrees with Stein's view that
``Kryptos was meant to be solved with pencil and paper'' \citep{Markoff1999}. The worksheets say nothing, however,
about how the \emph{keyword} ABSCISSA was chosen. That choice comes before any worksheet. Gillogly's hypothesis concerns
only that upstream step: a short program, run once, could screen a dictionary for keywords whose one-letter
misalignment of the final words reads as English. Hand encipherment of the chosen text would follow exactly as the
worksheets show. Hand encipherment and computer-aided keyword selection are therefore fully compatible, and the
worksheets cannot discriminate between chance and design. The circling in line~14 shows that Sanborn knew which letter
he had left out. That fits his account of a deliberate, aesthetic omission, but it does not show whether the
consequences of the omission were foreseen.

\section{Mechanics of the misalignment}\label{sec:mechanics}

Deleting the ciphertext letter at index 361 moves every later ciphertext letter one place earlier, so the letter
enciphered under key letter $k_j$ is deciphered under $k_{j-1}$. From Eq.~\eqref{eq:enc}, the reader recovers
\begin{equation}\label{eq:mis}
p'_i = \KA\big[\,\iota(p_i) + \delta_j \bmod 26\,\big],\qquad \delta_j = \iota(k_j)-\iota(k_{j-1}),
\end{equation}
where $j$ is the true key index. For ABSCISSA the key indices in $\KA$ are $(7,8,6,9,15,6,6,7)$. The cyclic
difference vector is therefore
\[
\delta = (\delta_0,\ldots,\delta_7) = (0,\,1,\,24,\,3,\,6,\,17,\,0,\,1),
\]
where $\delta_0$ compares the final \ct{A} with the initial \ct{A} across the period boundary. The tail starts at key
index $362 \bmod 8 = 2$, so the eight letters receive the shifts shown in Table~\ref{tab:mech}.

\begin{table}[h]
\centering
\caption{The one-place misalignment of the K2 ending. Shifts are in the KRYPTOS alphabet $\KA$.}
\label{tab:mech}
\begin{tabular}{lcccccccc}
\toprule
true plaintext & \ct{L} & \ct{A} & \ct{Y} & \ct{E} & \ct{R} & \ct{T} & \ct{W} & \ct{O}\\
key letter $k_j$ & \ct{S} & \ct{C} & \ct{I} & \ct{S} & \ct{S} & \ct{A} & \ct{A} & \ct{B}\\
ciphertext & \ct{W} & \ct{J} & \ct{L} & \ct{L} & \ct{A} & \ct{E} & \ct{T} & \ct{G}\\
read with $k_{j-1}$ & \ct{B} & \ct{S} & \ct{C} & \ct{I} & \ct{S} & \ct{S} & \ct{A} & \ct{A}\\
shift $\delta_j$ & 24 & 3 & 6 & 17 & 0 & 1 & 0 & 1\\
as read & \ct{I} & \ct{D} & \ct{B} & \ct{Y} & \ct{R} & \ct{O} & \ct{W} & \ct{S}\\
\bottomrule
\end{tabular}
\end{table}

Two structural facts follow, and both raise the chance probability well above a naive $26^{-8}$ estimate.
\begin{itemize}
\item \emph{Fixed letters.} The doubled \ct{SS} in ABSCISSA and the \ct{A}\ldots\ct{A} wrap across the period boundary
give $\delta=0$ at two positions, so \ct{R} and \ct{W} of \ct{LAYERTWO} pass through unchanged.
\item \emph{Near-fixed letters.} Two further shifts equal one place in $\KA$. Because $\KA$ begins
\ct{KRYPTOSAB\ldots}, a one-place shift sends \ct{T}$\to$\ct{O} and \ct{O}$\to$\ct{S}, so \ct{TWO} becomes \ct{OWS}
while keeping a common English letter pattern.
\end{itemize}
Only four of the eight letters are substantially randomised. The probability that a random key has $\delta_j=0$ at
any given position is $1/26$; ABSCISSA has two such positions out of eight.

\section{What counts as an English phrase?}\label{sec:english}

Any probability of ``reading as English'' depends on how ``English'' is defined, and a post-hoc definition can be
tuned to make an observation look either commonplace or miraculous. To avoid this we fixed the four automatic criteria in a
written protocol before any null-model experiment was run. We added the fifth (C5) after a small pilot of E1 and
before the main experiments. Every amendment is recorded with its timing and reason; the complete protocol is in the
supplementary material. Four criteria are automatic and one uses blinded ratings. Each is calibrated
so that the observed reading \ct{IDBYROWS} lies exactly on the pass threshold: a null string passes if it is \emph{at
least as English as \ct{IDBYROWS}} by that measure.

\paragraph{Lexicon.} Word frequencies come from Norvig's list of the 333{,}333 most frequent words of the Google Web
Trillion Word Corpus \citep{Norvig2009,Norvig_ngrams,BrantsFranz2006}. To remove web debris, a word is admitted only
if it appears in Webster's Second International (the Unix \ct{web2} list; \citealp{web2README}), in the 27k-word
Oxford list distributed with the colossus solver, or as one of their regular inflections. Words of four or more
letters are also admitted from the 466k-word dwyl list \citep{dwyl_englishwords}. The only single-letter words allowed
are \ct{A} and \ct{I}. $L_N$ denotes the $N$ most frequent admitted words. In this lexicon \ct{ID} has rank 621 and
\ct{ROWS} rank 7322. \ct{ID} is a headword of Webster's Second (the psychoanalytic \emph{id}) as well as a common
abbreviation, so no principled filter excludes it.

\paragraph{C1 (lexical segmentation).} The eight letters split into at most four words of $L_N$. We report
$N\in\{5{,}000;\,20{,}000\}$ (other values in the supplement). \ct{IDBYROWS} first passes at $N=7322$.

\paragraph{C2 (unigram likelihood; primary).} $U(s)=\max\sum_w \log_{10}P(w)$ over segmentations of $s$ into at most
four words of $L_{50{,}000}$. A string passes if $U(s)\ge U(\ct{IDBYROWS})=-10.84$. For comparison,
$U(\ct{LAYERTWO})=-7.46$ and $U(\ct{THEMANIS})=-7.01$.

\paragraph{C2b (bigram likelihood).} As C2, but scored with Norvig's word-bigram counts and stupid back-off
($\alpha=0.4$). This rewards word sequences that are attested together.

\paragraph{C3 (character quadgrams).} The mean $\log_{10}$ quadgram probability under the standard English quadgram
table used by the colossus solver. It needs no segmentation.

\paragraph{C4 (space-aware sixgrams).} The best placement of up to three word spaces, scored by the mean $\log_{10}$
probability of space-inclusive character sixgrams. These were estimated from 798 Project Gutenberg books (435M
letters), so the score reflects book English rather than web text and is independent of the word lists.

\paragraph{C5 (grammaticality).} C1--C4 measure lexical plausibility, not grammar. Many strings that pass C2 are word
salad (e.g.\ \ct{CAR YEAR I}). Gillogly's claim concerns ``perfectly grammatical English'', so every distinct string
that passes C2 in the primary condition, and every distinct dictionary-attack ending that passes C2
(Section~\ref{sec:e5}), was rated blind on a 0--2 scale. The sheet was shuffled and mixed with hidden controls
(\ct{IDBYROWS}, \ct{LAYERTWO}) and decoys. Score 1 means ``a grammatically well-formed fragment with a plausible
meaning, even if terse'', and score 2 means ``a clearly natural phrase''. A string passes C5 if its median rating is
at least 1, so it reads as English at least as well as \ct{ID BY ROWS}. The raters were three independent instances of
a large language model (Claude), each given the same fixed rubric and only the raw string; this is a limitation we
return to in Section~\ref{sec:validity}. Then $p(\mathrm{C5}) = p(\mathrm{C2})\times f$, where $f$ is the fraction of C2
passers that pass C5.

\section{Experiments}\label{sec:experiments}

All code runs on a single core and is deterministic given the stated seeds. It reproduces both endings from the
370-letter corrected K2.

\paragraph{E1: uniform strings.} $10^7$ uniformly random eight-letter strings ($10^6$ for C4). This gives the density of
English-like strings in the space and serves as a sanity check.

\paragraph{E2: English endings under ABSCISSA (primary).} The null hypothesis is that the omission was an accident and
that ABSCISSA and the message were chosen without regard to it. The ending is then an arbitrary piece of English
enciphered under ABSCISSA, and we ask how often its misaligned reading is English. We take every eight-letter string
formed by whole consecutive words (``word-aligned'', like \ct{LAYER TWO}) from three corpora: Norvig's \ct{big.txt}
(a 6.5\,MB concatenation of public-domain books; primary), the King James Bible, and an OCR text of Howard
Carter's \emph{The Tomb of Tut-ankh-Amen}, the source of K3. We misalign each string at the true key phase and
evaluate all distinct strings exhaustively, weighted by how often they occur. Variants use arbitrary eight-letter
windows and all eight key phases.

\paragraph{E3: random keys.} As E2 (\ct{big.txt}, word-aligned), but each ending is enciphered under a fresh random key
in one of three ways: uniform length 8; uniform length 4--12 at a random phase; or a random eight-letter word of
\ct{web2}. This measures how special ABSCISSA's fixed letters are.

\paragraph{E4: where the letter is dropped.} An English reading is plausible only because the omission falls nine
letters from the end. For tail lengths $L=1,\ldots,30$ we estimate $p(L)$, the probability that a misaligned English
tail of length $L$ segments completely into at most $\lceil L/2\rceil$ words of $L_{20{,}000}$. Averaging over a
uniformly random omission point in 370 letters gives the probability of any English misreading. We also test each of
the 370 possible deletion points in the real K2.

\paragraph{E5: Gillogly's reverse dictionary attack.}\label{sec:e5} We fix the true plaintext and take every
alphabetic word of length 3--15 in three dictionaries as a candidate key: \ct{web2} (Webster's Second, 1934, a list
contemporary with Kryptos's construction), the 27k-word Oxford list, and the 466k-word dwyl list. For each key we
encipher \ct{LAYERTWO} at its true phase ($362 \bmod |k|$), read it one key position early, and score the result. Keys
that leave the tail unchanged (e.g.\ \ct{AAA}) produce no second reading and do not count as hits. We record the hit
rate, the hits, and where ABSCISSA falls among them in alphabetical order.

\section{Results}\label{sec:results}

\subsection{How rare is ``English''?}
Table~\ref{tab:rates} gives the pass rates of every criterion under the null models E1--E3. Three findings stand out.

\emph{First}, lexical segmentation alone (C1) is a poor test. About 5\% of \emph{uniformly random} eight-letter
strings split into at most four of the 20{,}000 commonest words (e.g.\ \ct{CAR YEAR I}). A criterion of this kind would
make \ct{ID BY ROWS} unremarkable, and it is the reason we calibrate on \ct{IDBYROWS} itself.

\begin{figure}[t]
\centering
\includegraphics[width=0.85\textwidth]{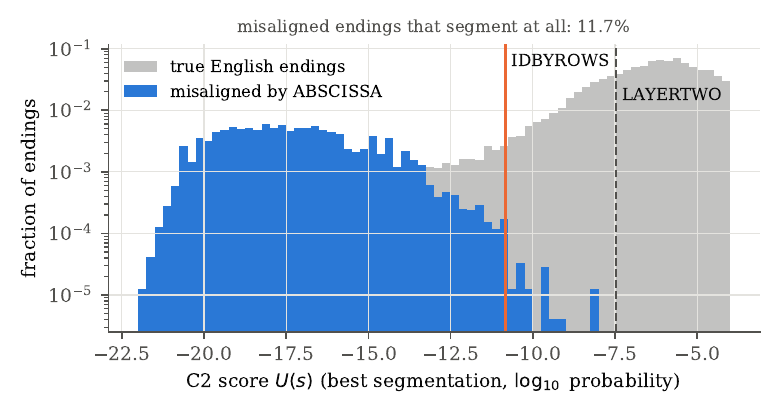}
\caption{Distribution of the C2 score (log-probability of the best segmentation) for the \nEtwo{} word-aligned English
endings of \ct{big.txt} (grey) and for the same endings misaligned by ABSCISSA at the true phase (blue). Endings with
no segmentation are omitted. The misaligned \ct{IDBYROWS} (orange) lies at the threshold; only 30 misaligned endings
reach it.}
\label{fig:hist}
\end{figure}

\emph{Second}, under the primary model (E2: word-aligned English endings from \ct{big.txt}, enciphered and misaligned
exactly as in K2) the probability of a reading at least as likely as \ct{IDBYROWS} is
\[
P(\mathrm{C2}) = \pEtwoCtwo\quad\text{(95\% interval }\pEtwoCtwoCI\text{)},
\]
that is, 30 of the \nEtwo{} endings (21 distinct strings) in the corpus. The bigram, quadgram and space-aware criteria
agree within a factor of about ten. Requiring C2 and C4 together gives \pEtwoCtwoCfour. The other corpora give rates
within a factor of two. Arbitrary windows, which need not begin and end at word boundaries, give rates about three
times higher. Figure~\ref{fig:hist} shows where \ct{IDBYROWS} falls in the distribution: only 11.7\% of misaligned
endings can be segmented into words at all, and \ct{IDBYROWS} sits in the extreme upper tail of those.

\emph{Third}, the fixed letters of Section~\ref{sec:mechanics} do not, on balance, help. Random keys (E3) give
$P(\mathrm{C2}) \approx \pEthreeCtwo$, about twice the ABSCISSA rate at the true phase. Averaged over all eight phases,
ABSCISSA gives $8.9\times10^{-4}$, because other phases place its zero and one-step shifts on different letters. The
true phase is therefore somewhat \emph{less} favourable than average. The fixed \ct{R} and \ct{W} were necessary for this
particular reading, but they do not make English readings generally more likely.

\begin{table}[t]
\centering
\caption{Pass rates of the English criteria. A misaligned (or random) string passes C2--C4 if it scores at least as
well as \ct{IDBYROWS}. E2 rates are exact over the corpora, weighted by occurrence. The C4 column for arbitrary windows
is from an unweighted subsample of $3\times10^5$.}
\label{tab:rates}
\scriptsize
\begin{tabular}{lrrrrrrr}
\toprule
Condition & C1\textsubscript{5k} & C1\textsubscript{20k} & C2 & C2b & C3 & C4 & C2$\wedge$C4 \\
\midrule
\multicolumn{8}{l}{\emph{E1: uniform random strings}}\\
uniform, $n=10^7$ & \ensuremath{4.1\times10^{-3}} & \ensuremath{0.049} & \ensuremath{2.5\times10^{-4}} & \ensuremath{2.6\times10^{-4}} & \ensuremath{5.9\times10^{-3}} & \ensuremath{1.2\times10^{-3}} & \ensuremath{1.4\times10^{-4}} \\
\multicolumn{8}{l}{\emph{E2: English endings misaligned under ABSCISSA}}\\
big.txt, word, true phase & \ensuremath{5.3\times10^{-3}} & \ensuremath{0.085} & \ensuremath{1.2\times10^{-4}} & \ensuremath{1.3\times10^{-4}} & \ensuremath{0.011} & \ensuremath{1.4\times10^{-3}} & \ensuremath{5.3\times10^{-5}} \\
big.txt, word, all phases & \ensuremath{8.2\times10^{-3}} & \ensuremath{0.099} & \ensuremath{8.9\times10^{-4}} & \ensuremath{8.6\times10^{-4}} & \ensuremath{0.012} & \ensuremath{2.9\times10^{-3}} & \ensuremath{6.0\times10^{-4}} \\
big.txt, window, true phase & \ensuremath{6.7\times10^{-3}} & \ensuremath{0.096} & \ensuremath{3.8\times10^{-4}} & \ensuremath{4.5\times10^{-4}} & \ensuremath{0.012} & \ensuremath{1.9\times10^{-3}} & \ensuremath{1.8\times10^{-4}} \\
big.txt, window, all phases & \ensuremath{8.9\times10^{-3}} & \ensuremath{0.100} & \ensuremath{5.9\times10^{-4}} & \ensuremath{6.1\times10^{-4}} & \ensuremath{0.013} & \ensuremath{3.0\times10^{-3}} & \ensuremath{3.8\times10^{-4}} \\
KJV, word, true phase & \ensuremath{5.3\times10^{-3}} & \ensuremath{0.090} & \ensuremath{1.5\times10^{-4}} & \ensuremath{1.8\times10^{-4}} & \ensuremath{0.014} & \ensuremath{1.6\times10^{-3}} & \ensuremath{6.1\times10^{-5}} \\
KJV, word, all phases & \ensuremath{8.2\times10^{-3}} & \ensuremath{0.099} & \ensuremath{6.2\times10^{-4}} & \ensuremath{6.7\times10^{-4}} & \ensuremath{0.015} & \ensuremath{2.9\times10^{-3}} & \ensuremath{4.2\times10^{-4}} \\
KJV, window, true phase & \ensuremath{6.3\times10^{-3}} & \ensuremath{0.096} & \ensuremath{4.6\times10^{-4}} & \ensuremath{5.5\times10^{-4}} & \ensuremath{0.012} & \ensuremath{1.9\times10^{-3}} & \ensuremath{1.8\times10^{-4}} \\
KJV, window, all phases & \ensuremath{8.7\times10^{-3}} & \ensuremath{0.099} & \ensuremath{6.2\times10^{-4}} & \ensuremath{6.8\times10^{-4}} & \ensuremath{0.014} & \ensuremath{3.1\times10^{-3}} & \ensuremath{3.6\times10^{-4}} \\
Carter, word, true phase & \ensuremath{5.2\times10^{-3}} & \ensuremath{0.082} & \ensuremath{7.2\times10^{-5}} & \ensuremath{1.4\times10^{-4}} & \ensuremath{0.011} & \ensuremath{1.9\times10^{-3}} & \ensuremath{0} \\
Carter, word, all phases & \ensuremath{7.3\times10^{-3}} & \ensuremath{0.098} & \ensuremath{7.0\times10^{-4}} & \ensuremath{7.6\times10^{-4}} & \ensuremath{0.013} & \ensuremath{3.1\times10^{-3}} & \ensuremath{3.7\times10^{-4}} \\
Carter, window, true phase & \ensuremath{6.6\times10^{-3}} & \ensuremath{0.096} & \ensuremath{3.5\times10^{-4}} & \ensuremath{4.5\times10^{-4}} & \ensuremath{0.012} & \ensuremath{2.1\times10^{-3}} & \ensuremath{1.7\times10^{-4}} \\
Carter, window, all phases & \ensuremath{8.7\times10^{-3}} & \ensuremath{0.099} & \ensuremath{5.6\times10^{-4}} & \ensuremath{5.7\times10^{-4}} & \ensuremath{0.014} & \ensuremath{2.9\times10^{-3}} & \ensuremath{3.2\times10^{-4}} \\
\multicolumn{8}{l}{\emph{E3: big.txt word-aligned endings, random keys ($n=10^6$ each)}}\\
uniform, length 8 & \ensuremath{4.0\times10^{-3}} & \ensuremath{0.049} & \ensuremath{2.6\times10^{-4}} & \ensuremath{2.8\times10^{-4}} & \ensuremath{6.0\times10^{-3}} & \ensuremath{1.2\times10^{-3}} & \ensuremath{1.4\times10^{-4}} \\
uniform, length 4--12 & \ensuremath{4.3\times10^{-3}} & \ensuremath{0.049} & \ensuremath{2.8\times10^{-4}} & \ensuremath{2.8\times10^{-4}} & \ensuremath{6.0\times10^{-3}} & \ensuremath{1.2\times10^{-3}} & \ensuremath{1.5\times10^{-4}} \\
web2 8-letter words & \ensuremath{4.4\times10^{-3}} & \ensuremath{0.052} & \ensuremath{2.9\times10^{-4}} & \ensuremath{3.0\times10^{-4}} & \ensuremath{6.5\times10^{-3}} & \ensuremath{1.3\times10^{-3}} & \ensuremath{1.5\times10^{-4}} \\
\bottomrule
\end{tabular}
\end{table}

\subsection{Grammaticality (C5)}
Lexical likelihood is not grammaticality. The 21 distinct C2 passers of the primary condition include \ct{OF IF SOON},
\ct{SHE PAYEE} and \ct{PIG DEWEY}. Three raters, blind to the purpose of the study and to the origin of each string,
rated 147 items: the 21 E2 passers, 104 distinct dictionary-attack endings (E5), 20 random-string C2 passers as decoys,
and the two hidden controls. All three gave \ct{IDBYROWS} a score of 1 (``ID BY ROWS'') and \ct{LAYERTWO} a score of 2.
The raters agreed exactly on \agreeCfive\% of items. Only two of the 21 E2 passers were judged grammatical: \ct{A BAD
SNAP} and \ct{ALAS SONS}. This gives
\[
P(\mathrm{C5}) = \pEtwoCfive\quad\text{(95\% interval } \pEtwoCfiveCI\text{)},
\]
about one English ending in $10^5$. Two of the 20 random-string decoys also passed (\ct{IF YOU FAX}, \ct{GLARE CAP}).
That rate is consistent with the E2 fraction ($2/21$) and is a reminder that C5 sets a low bar: a terse but grammatical
fragment such as \ct{ID BY ROWS}.

\subsection{Where the letter was dropped (E4)}
\begin{figure}[t]
\centering
\includegraphics[width=0.85\textwidth]{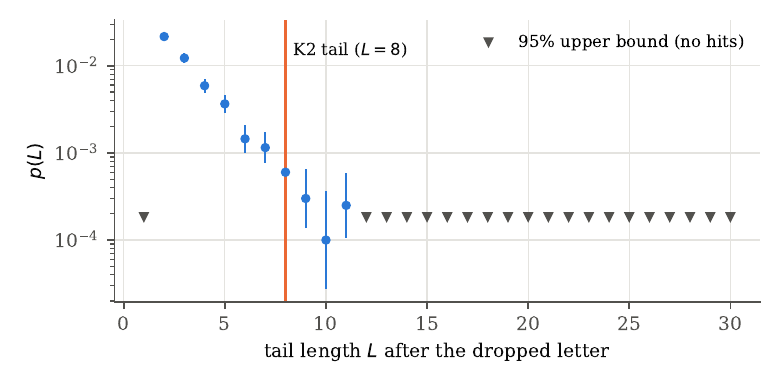}
\caption{E4: probability $p(L)$ that the misaligned tail of length $L$ following a dropped letter reads at least as well
per letter as \ct{IDBYROWS} ($2\times10^4$ English tails per $L$, random ABSCISSA phase; bars are 95\% intervals,
triangles are upper bounds where no tail passed).}
\label{fig:pL}
\end{figure}

Figure~\ref{fig:pL} shows $p(L)$, the probability that a misaligned English tail of length $L$ reads, per letter, at
least as well as \ct{IDBYROWS}. It falls roughly geometrically, from $2\times10^{-2}$ at $L=2$ to \pLeight{} at
$L=8$ (all phases), and no tail longer than eleven letters passed in $2\times10^4$ trials. An English misreading is
possible only because Sanborn's omission fell within a dozen letters of the end of K2. Averaging over an omission point
chosen uniformly in the 370 letters gives \pAvgDeletion{}. In the real K2, the only deletion points that yield
English-like tails are index 361 (the actual one, \ct{IDBYROWS}) and indices 363 and 365, whose tails are the suffixes
\ct{BYROWS} and \ct{ROWS} of the same reading.

\subsection{The reverse dictionary attack (E5)}
\begin{figure}[t]
\centering
\includegraphics[width=0.85\textwidth]{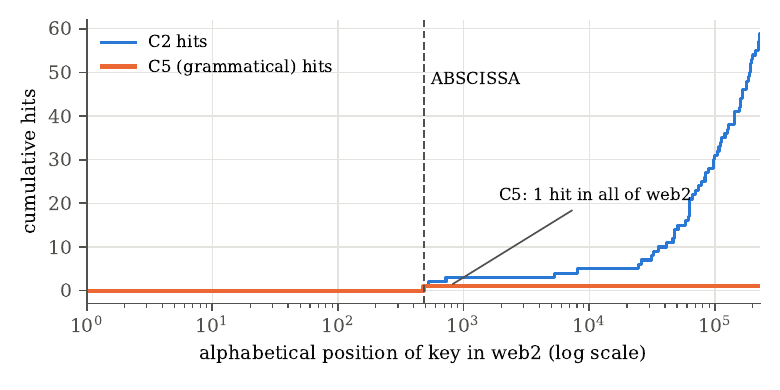}
\caption{E5: cumulative C2 hits (lexical) and C5 hits (grammatical) as the web2 dictionary is scanned alphabetically
for a K2 keyword. ABSCISSA (dashed) is both the first lexical hit and the only grammatical hit.}
\label{fig:cum}
\end{figure}

Table~\ref{tab:e5} gives the result of Gillogly's proposed search. Under the lexical criteria the hit rate over
dictionary keys is the same as for random strings ($\approx 2.6\times10^{-4}$ for C2). This is consistent with E1 and
E3, and shows that dictionary words, as keys, carry no special tendency to produce English. Webster's Second contains
\nWebAny{} candidate keys, and a search over it would have offered the designer \webCtwoHitsAll{} lexical (C2) hits,
almost all of them word salad (\ct{RAND PUCK}, \ct{LOS WE USA}, \ct{SACRED DJ}). Under C5 there is exactly
\textbf{one} hit in Webster's Second: ABSCISSA itself. In Webster's Second, ABSCISSA is also the alphabetically first
hit under every criterion calibrated on \ct{IDBYROWS} (C2--C5). In the dwyl list it is the first eight-letter hit under
every such criterion, and among keys of all lengths it is first under C2 and C5 (second and third under C4 and C3).
Figure~\ref{fig:cum} shows the cumulative hits along the alphabetical key list. ABSCISSA is the 480th web2 key (73rd of
the \nWebEight{} eight-letter keys); no earlier key produces any C2 hit. The much larger dwyl list adds five more
grammatical endings: \ct{A CAB LOAD} (FLACHERY), \ct{EEG FILES} (QUINTONS), \ct{BOBS SOUP}, \ct{RAM BY MAC} and
\ct{TO LAND HQ}, none of whose keys is in Webster's Second. The 27k-word Oxford list does
not contain ABSCISSA and yields no C5 hit at all.

\begin{table}[t]
\centering
\caption{E5: the reverse dictionary attack. Each dictionary word is used as the K2 key; the ending \ct{LAYERTWO} is
enciphered at its true phase and read one key position early. ``Hit rate'' is over all keys of length 3--15; keys that
leave the tail unchanged are not hits. Ranks are in alphabetical order among hits.}
\label{tab:e5}
\small
\begin{tabular}{llrrrrr}
\toprule
Dictionary & Criterion & Keys & Hit rate & Hits (len 8) & \multicolumn{2}{c}{ABSCISSA rank among hits}\\
 & & & & & len 8 & any len\\
\midrule
web2 (Webster's 2nd) & C2 & 227{,}485 & \ensuremath{2.6\times10^{-4}} & 9 & 1 & 1 \\
 & C4 & 227{,}485 & \ensuremath{9.7\times10^{-4}} & 26 & 1 & 1 \\
 & C2$\wedge$C4 & 227{,}485 & \ensuremath{1.8\times10^{-4}} & 5 & 1 & 1 \\
 & C5 & 227{,}485 & \ensuremath{4.4\times10^{-6}} & 1 & 1 & 1 \\
Oxford (27k) & C2 & 25{,}844 & \ensuremath{1.2\times10^{-4}} & 0 & -- & -- \\
 & C4 & 25{,}844 & \ensuremath{7.7\times10^{-4}} & 3 & -- & -- \\
 & C2$\wedge$C4 & 25{,}844 & \ensuremath{7.7\times10^{-5}} & 0 & -- & -- \\
 & C5 & 25{,}844 & \ensuremath{0} & 0 & -- & -- \\
dwyl (466k) & C2 & 404{,}398 & \ensuremath{2.7\times10^{-4}} & 20 & 1 & 1 \\
 & C4 & 404{,}398 & \ensuremath{9.5\times10^{-4}} & 50 & 1 & 2 \\
 & C2$\wedge$C4 & 404{,}398 & \ensuremath{1.5\times10^{-4}} & 9 & 1 & 1 \\
 & C5 & 404{,}398 & \ensuremath{1.5\times10^{-5}} & 5 & 1 & 1 \\
\bottomrule
\end{tabular}
\end{table}

\section{A second case: the \emph{Kryptos} model}\label{sec:prek}

\subsection{The object}
\begin{figure}[t]
\centering
\includegraphics[width=0.85\textwidth]{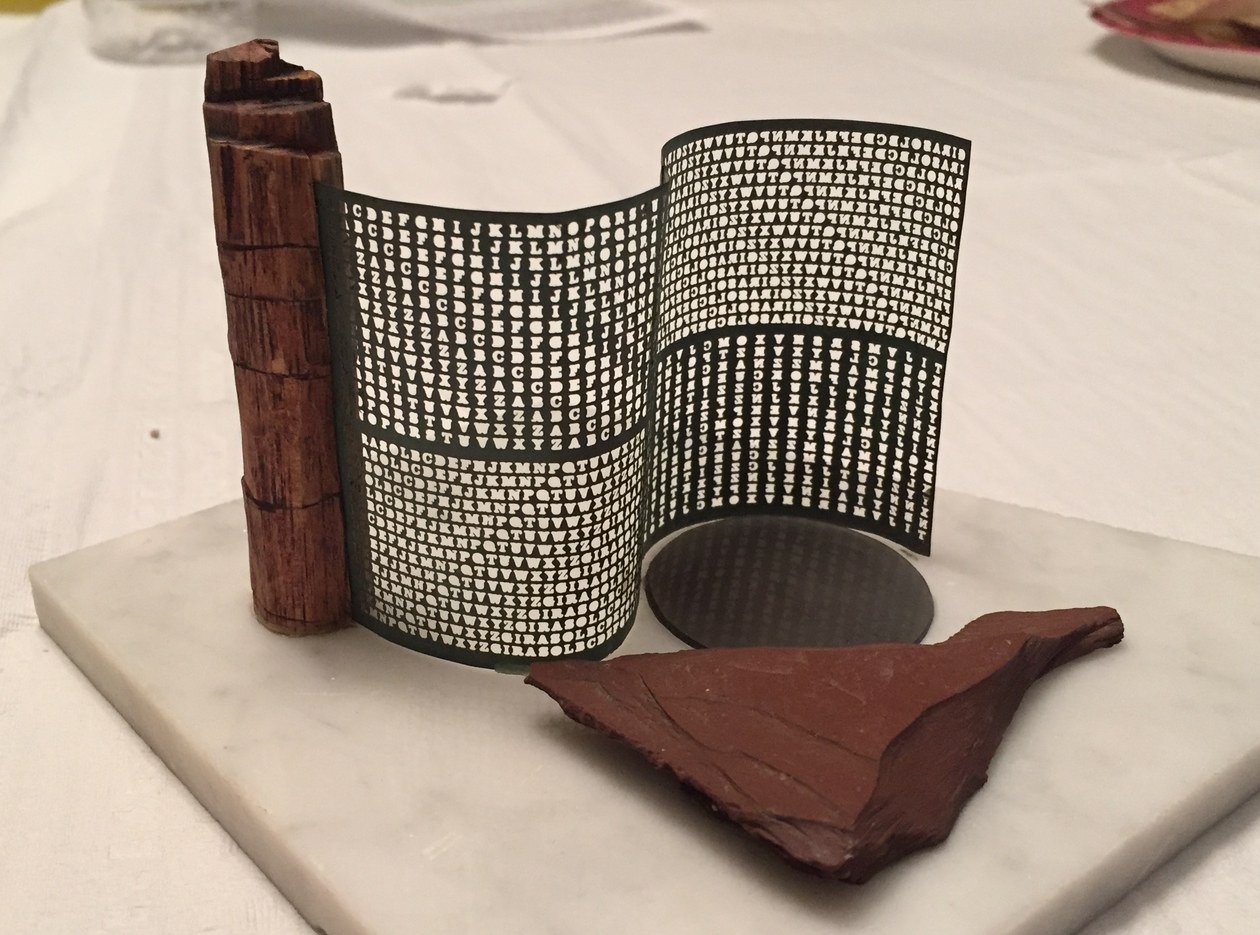}
\caption{The \emph{Kryptos} model (``Pre-K'') shown by Ed Scheidt at the workshop of 24 October 2015. Upper left: the
plain tableau. Lower left and upper right: the GIRASOL tableau. Lower right, seen from behind where the screen curves:
the 147-letter ciphertext. Photograph: Klaus Schmeh \citep{Schmeh2015Garage,Schmeh2015Model}, cropped, with metadata removed.}
\label{fig:prek}
\end{figure}

At a Kryptos workshop held at his home on 24 October 2015, Ed Scheidt showed a shoebox-sized model of the sculpture
(Figure~\ref{fig:prek}). According to Klaus Schmeh's report, Sanborn had made the model himself and given it to
Scheidt in 1988 \citep{Schmeh2015Garage,Schmeh2015Model}. Among enthusiasts it is known as \emph{Pre-K}. On a marble
base stand a wooden column, a stone and an S-shaped perforated screen. The screen carries a plain Vigen\`ere tableau
truncated to 13 rows and 23 columns, a full tableau keyed by the word GIRASOL (Spanish ``sunflower''; also a fire
opal),
\[
\mathcal{G} = \ct{GIRASOLBCDEFHJKMNPQTUVWXYZ},
\]
and a panel of 147 ciphertext letters in seven lines of 21. Within weeks, a reader of Schmeh's blog (``Narga'') and the
workshop participant Bill Briere found that the panel is a plain Vigen\`ere encipherment ($c_i=p_i+k_i \bmod 26$) with
the key RUG \citep{Schmeh2015Model}. The plaintext is a sentence about cryptography:
\begin{quote}\raggedright
\ct{CODES MAY BE DIVIDED INTO TWO DIFFERENT CLASSES NAMELY SUBSTITUTIONAL AND TRANSPOSITIONAL TYPES THE
TRANSPOSITIONAL BEING THE HARDEST TO DECIPHER WITHOUT THE KEY}
\end{quote}
A companion study gives a full account of the model's cipher \citep{Blake2026Model}. Three findings matter here.
(i) The engraved text contains three hand slips (\ct{INTU}, \ct{DECHPHER}, \ct{WHTHOUT}) of the kind seen in K1--K3.
(ii) After ciphertext position 132 the decryption becomes gibberish, \ct{\ldots WHTHOUT T\,PNQJHFCDZDHIU}. The only
one-letter repair is to insert a second \ct{N} beside the \ct{N} at position 133. In the ciphertext the plaintext
\ct{TH} of \ct{THE} under key letters \ct{UG} gives \ct{NN}, and the engraving has only one \ct{N}. With the letter
restored the text reads \ct{WITHOUT THE KEY} and is followed by nine letters of padding, \ct{ETRANSEWJ}, a phase-aligned
restart of \ct{\ldots TH\textbf{E TRANS}POSITIONAL}. (iii) The restored text has 148 letters for a $7\times21=147$-cell
panel. The GIRASOL tableau plays no part in the encipherment.

The model is therefore the third polyalphabetic cipher by Sanborn whose solution is known, after K1 (key PALIMPSEST)
and K2 (ABSCISSA). It shares with K2 the feature at the centre of this paper: one ciphertext letter is missing close
to the end of the message, 9 letters from the end in K2 and 14 in the model. In 2015 Jim Melichar noticed a second
oddity, which he shared privately and which has not been published \citep{Melichar2026}. The last 15 engraved
letters, which run from the last correctly read letter through the misaligned tail, decrypt under a nearly constant
key to an English phrase that echoes the ending of K2:
\[
\begin{array}{r@{\quad}l}
\text{ciphertext (132--146)} & \ct{KNVEKPYZIUTJYCA}\\
\text{key} & \ct{RRRRRRGVGGGGGGW}\\
\text{plaintext} & \ct{TWENTY SECONDS WE}
\end{array}
\]
K2's plaintext reaches its own dropped letter through \ct{\ldots FORTY FOUR SECONDS WEST}. The key consists of two
constant runs, of \ct{R} and of \ct{G} (the first and last letters of RUG), with two single-letter exceptions, \ct{V} and
\ct{W}. A single run of \ct{R} gives \ct{TWENTY HIRDCSHLJ}, and a single run of \ct{G} gives \ct{\ldots STCONDSWU}. We ask two
questions: whether the missing \ct{N} looks accidental, and how often a reading like \ct{TWENTY SECONDS WE} arises by
chance.

\subsection{The missing N (E6)}
\paragraph{No same-key second reading.} In K2 the dropped letter turns \ct{LAYERTWO} into \ct{IDBYROWS} under the
\emph{same} key. The model's omission does not do this. Read with RUG, the misaligned tail is \ct{\pkRawTail}, and none
of its suffixes passes the E4 criterion (per-letter score at least that of \ct{IDBYROWS}). The companion study's
reverse dictionary attack found that none of \pkRevKeys{} dictionary keys would have made this omission read as English
\citep{Blake2026Model}. So the model has no K2-type layer. Melichar's reading requires a different key.

\paragraph{Where the letter was lost.} The missing letter lies in the last line of the panel, which needs 22 letters
for 21 cells, and it is one of a doubled pair \ct{NN}. Table~\ref{tab:e6} gives the probability of that location under
several accounts of the loss. A designer who dropped a letter in order to create a second reading would place it near
the end, as the E4 analysis of K2 shows, but would have no reason to prefer a doubled letter. Against an accident
equally likely anywhere in the 148 letters, the location favours design by a factor of \pkLRuniform. But that model
ignores the overflow. Once the last line is known to be one letter too long, a loss in that line is expected
($\Lambda=\pkLRlayout$). If the loss was a copying slip, the doubled \ct{NN} is the classic site (haplography), and the
location favours accident ($\Lambda=\pkLRhap$ against haplography anywhere, \pkLRlayhap{} against haplography in the
overflowing line). As in K2, where Sanborn said he omitted the \ct{X} to balance a line
\citep{Block2006NPR}, the omission is best explained by fitting the text to the layout. Its location carries no
evidence of design.

\begin{table}[t]
\centering
\caption{E6: the probability that a single lost letter falls in the model's overflowing last line and at a doubled
letter, as observed, under several accounts of the loss. $\Lambda$ is the likelihood ratio for a drop designed to
create a second reading (placed in the last line, with no preference for doubled letters) against each account.}
\label{tab:e6}
\small
\begin{tabular}{lrrrr}
\toprule
Account of the loss & last line & doubled & both & $\Lambda$\\
\midrule
accident, uniform over 148 letters & 0.149 & 0.068 & 0.0068 & 6.73 \\
dropped to fit the last line & 1.000 & 0.045 & 0.0455 & 1 \\
haplography, any doubled letter & 0.100 & 1.000 & 0.1000 & 0.455 \\
haplography in the last line & 1.000 & 1.000 & 1.0000 & 0.0455 \\
design (drop in the last line) & 1.000 & 0.045 & 0.0455 & -- \\
\bottomrule
\end{tabular}
\end{table}

\paragraph{The omission is needed for the reading.} With the \ct{N} restored, the same 15-letter window starts
\ct{KNNVEK\ldots} and the best reading in the key class defined below is \ct{\pkRestoredReading} (score \pkRestoredScore,
far below the threshold). Melichar's reading therefore exists only because the letter is missing.

\subsection{The TWENTY SECONDS WE reading (E7)}
\paragraph{Null model.} A reading obtained by choosing the key letter by letter proves nothing, since any 15 letters
can be made to say anything. What makes Melichar's reading notable is the simplicity of its key. We therefore define
the chance event by the key's complexity, as observed. $\KC_{\text{RUG}}$ is the class of keys made of at most two
constant runs whose letters are taken from RUG, plus at most two single-position exceptions of any letter.
$\KC_{26}$ is the same with run letters from the whole alphabet. The observed key lies in both. For a window $c$ we
take $B(c)$, the best C2 unigram score (at most five words of $L_{50{,}000}$) over all decryptions of $c$ by keys in
the class. The window passes if $B(c)\ge U(\ct{TWENTYSECONDSWE})=\pkUobs$. This threshold is far stricter per letter
than \ct{ID BY ROWS}: it is $\pkUobsPer$ per letter against $-1.35$.

\paragraph{Analytic bound.} Each key gives a different decryption, so the expected number of passing (key, reading)
pairs for a uniformly random window is $|\KC|\,N_E/26^{15}$. Here $N_E$ is the number of word sequences of total
length 15 that score at least \pkUobs{}, which we count exactly by dynamic programming over length and score. There
are $N_E=\pkNE$ such sequences, against $26^{15}\approx1.7\times10^{21}$ strings. Both factors are upper bounds: keys
are not deduplicated and some strings have several segmentations. The classes contain at most
$|\KC_{\text{RUG}}|=\pkSizeRUG$ and $|\KC_{26}|=\pkSizeTwentySix$ keys, so for uniform ciphertext the chance of a reading this good is at most
\[
q_{\text{RUG}} = \pkERUG,\qquad q_{26} = \pkETwentySix .
\]
Real ciphertext is not uniform, and the next paragraph calibrates these numbers against a realistic null.

\paragraph{Monte Carlo check.} We applied the identical search to 2000 windows built like the real one (16 letters of
English from \ct{big.txt}, enciphered with RUG at a random phase, second letter deleted) and to 2000 uniformly random
windows. Table~\ref{tab:e7} compares the observed exceedance rates with the analytic bound at relaxed thresholds,
where the simulation has resolution. For uniform windows the bound holds with room to spare (at $t=-16$ the simulated
rate is an eighth of the bound). Windows of RUG-enciphered English do better. A run of R or G decrypts about a third of
their letters correctly, which matters most at strict thresholds. In a further 50{,}000 such windows (Table~\ref{tab:e7}, E7e) their rate is 0.8 times
the bound at $t=-16$ and \pkCalC{} times the bound at $t=\pkCalT$, the strictest threshold with at least five
simulated exceedances (\pkCalK{} of \pkCalN). We therefore multiply every analytic estimate by a calibration factor $c=\pkCalC$, and by
$c=\pkCalCup$, the upper 95\% limit, in the sceptical case (PROTOCOL amendment~7). No simulated window reached the
observed score. The best simulated readings near the threshold are word salad (\ct{BASED THE DO CRIME},
\ct{WITH EYRE AGAINST}, \ct{FANTASY CLOSE A ON}), as the C2 passers of K2 were. A grammaticality requirement like C5
would make the model's reading rarer still, so the unigram criterion is conservative here.

\begin{table}[t]
\centering
\caption{E7: fraction of 15-letter windows whose best reading in the key class reaches threshold $t$. The Monte Carlo
rows use 2000 windows under $\KC_{\text{RUG}}$ and 100 under $\KC_{26}$; row E7e adds 50{,}000 realistic windows
under $\KC_{\text{RUG}}$. The analytic column is the bound
$|\KC|N_E(t)/26^{15}$, given as $>1$ where it exceeds 1.}
\label{tab:e7}
\footnotesize
\resizebox{\textwidth}{!}{\begin{tabular}{lrrrrrr}
\toprule
Null, class & $-20$ & $-18$ & $-16$ & $-14$ & $-12$ & $-11.25$ (obs.)\\
\midrule
$\KC_{\text{RUG}}$, RUG-enciphered English & 854/2000 & 323/2000 & 49/2000 & 7/2000 & 0/2000 & 0/2000 \\
$\KC_{\text{RUG}}$, uniform & 300/2000 & 78/2000 & 11/2000 & 1/2000 & 0/2000 & 0/2000 \\
$\KC_{\text{RUG}}$, same null, E7e & -- & -- & 1667/50{,}000 & 157/50{,}000 & 6/50{,}000 & 0/50{,}000 \\
$\KC_{\text{RUG}}$, analytic bound & $>1$ & \ensuremath{0.69} & \ensuremath{0.043} & \ensuremath{1.7\times10^{-3}} & \ensuremath{3.6\times10^{-5}} & \ensuremath{7.1\times10^{-6}} \\
$\KC_{\text{26}}$, RUG-enciphered English & 100/100 & 85/100 & 39/100 & 7/100 & 1/100 & 0/100 \\
$\KC_{\text{26}}$, uniform & 100/100 & 87/100 & 32/100 & 1/100 & 0/100 & 0/100 \\
$\KC_{\text{26}}$, analytic bound & $>1$ & $>1$ & $>1$ & \ensuremath{0.17} & \ensuremath{3.8\times10^{-3}} & \ensuremath{7.5\times10^{-4}} \\
\bottomrule
\end{tabular}
}%
\end{table}

\paragraph{The real text.} Under both classes the only reading of Melichar's window at or above the threshold is
\ct{TWENTY SECONDS WE} itself. Scanning every 15-letter window of the engraved ciphertext with $\KC_{\text{RUG}}$, the
only windows that reach the threshold are this one and the overlapping window two letters earlier
(\ct{RE TWENTY SECONDS}). Windows elsewhere in the text, all of which are correctly aligned, reach at best
\pkScanBestElse. So the reading is confined to the region made irregular by the missing letter. Its second word,
however, has a mundane source. The ciphertext \ct{YZIUTJ} enciphers \ct{ETRANS} twice, once in
``\ct{TH\textbf{E TRANS}POSITIONAL}'' and again in the padding restart. Read under a run of \ct{G} it gives
\ct{STCOND}, and one exception makes it \ct{SECOND}. In the correctly aligned text the same six letters produce the
next-best windows of the scan (\ct{BEEN IS SECOND}, \ct{ITS SECOND DO DIFF}, around position 80). \ct{SECONDS} is thus a
property of the padding, not of the omission. What the omission contributes is the run of \ct{R} that turns
\ct{KNVEKP} into \ct{TWENTY}, whose first letter is the correctly read \ct{T} of \ct{THE}.

\paragraph{Allowances.} Three further factors move the estimate, in opposite directions. (a) \emph{Other key forms.} A
searcher would also have accepted keys of other shapes that are no more complex. Summing the bound over forms whose
class is no larger than the observed one (three runs with one exception, four runs, and so on) gives
\pkQformsRUG{} for RUG letters and \pkQformsTwentySix{} for any letters. (b) \emph{Window choice.} A searcher of the
irregular tail could have started the window at any of about eight positions. (c) \emph{Theme.} The reading is not just
English: \ct{SECONDS} occurs in K2's plaintext. Of the $N_E$ qualifying sequences, a fraction $\tau_K=\pkTauK$ contain
a word of five or more letters from the K1--K3 plaintexts or the K4 clues. A fraction $\pkTauCoord$ contain a word of
K2's coordinate passage (\ct{SECONDS}, \ct{WEST}, the numerals and so on). These definitions were fixed after the
observation, so we use them only as sensitivity bounds.

\paragraph{Summary.} The chance probability of a reading as good as \ct{TWENTY SECONDS WE}, with a key as simple as
Melichar's, is about \pkQcentral{} in our central case: run letters from RUG, other key forms and eight window starts
allowed, calibrated to the realistic null. It ranges from \pkQgenerous{} (exact class, single window, theme counted) to
\pkQanyletters{} when the runs may use any letter, and \pkQsceptical{} with the upper calibration as well. The
restriction to the key's own letters is decisive. It matches how the reading was found, by running the key letters R
and G, and it is what a designer reusing the key's letters would produce. But we do not know which other letters a
searcher who had failed with R and G would have tried. This is
comparable to the K2 coincidence. But the two cases differ in kind. K2's second reading uses the same key and needs no
choices beyond the omission. The model's reading needs a second, irregular key, and a designer who wanted to hide
\ct{TWENTY SECONDS WEST} would have had no reason to use a key with two arbitrary exceptions, or to stop at \ct{WE}.

\subsection{Control: the same search on K1 and K2 (E9--E11)}\label{sec:control}
A reading found by searching keys might turn up in any of Sanborn's ciphers. As a control we applied the model's
search to K1 and K2 under their own system (Quagmire~III over $\KA$), with key runs drawn from their own key letters
(PALIMPSEST, ABSCISSA), and to the model with runs from RUG. The key class is slightly wider than in E7 (up to three
runs, at most two exceptions). This control is exploratory and was added after E8 (PROTOCOL amendment~8).

\paragraph{Ends.} For windows ending at the last letter, of 8 to 20 letters and scored per letter against
\ct{TWENTYSECONDSWE}, short windows pass in every text. K1 gives \ct{WE NUMBERS} and \ct{PERCENT RUN} (9--10 letters)
and K2 as built gives \ct{BREAKOUT} and \ct{OF DETROIT} (8--10 letters). At 15 letters only the model passes: its
per-letter score is \ctlPerFifteenPK, against \ctlPerFifteenKTwo{} for K2 and \ctlPerFifteenKOne{} for K1. Short
tails are cheap. What makes the model's reading unusual is its length, and that length is set by the omission, 14
letters from the end.

\paragraph{K2 with one edit.} The model's reading needs its missing letter, so we gave K2 the same chance. We tried
every single deletion or free insertion in the last 15 letters of K2 as built. None of the variants passes
(\ctlEtenPass{} against a chance expectation of \ctlEtenExp).

\paragraph{Anywhere in the text.} Of all 15-letter windows of the engraved texts, none in K1 or K2 reaches the
threshold, against chance expectations of \ctlNoEditExpKOne{} and \ctlNoEditExpKTwo. In the model the only passing
windows are two overlapping ones at the omission (\ct{OF TWENTY SECONDS}, \ct{TWENTY SECONDS IN}); the expectation
for the whole text is \ctlNoEditExpPK. Allowing one edit anywhere makes passing windows common in all three texts
(\ct{TELEPHONE CAN WHO}, \ct{BARGAINS CONCEAL}), as the analytic expectations predict, and such readings are
unremarkable.

The control therefore supports the specificity of the model's reading. Unless an edit is allowed, the same search
finds nothing comparable in K1 or K2, and in the model it finds the reading only where the letter is missing. One
caution follows from the last figure. If the whole text, and not only the irregular tail, is counted as the space in
which a reading could have appeared, the model's chance probability rises to about \ctlNoEditExpPK. That is close to
the any-letters case of Section~\ref{sec:combined}. Our central case counts only the tail, because a second reading
over correctly deciphered text would be a different observation from the one at issue.

\section{Chance or design?}\label{sec:design}

\subsection{Hypotheses}
\begin{description}
\item[$H_C$ (chance).] Sanborn's account. The keyword ABSCISSA and the message were chosen for their meaning. The
\ct{X} was dropped after the fact for visual balance, and the readability of the misaligned ending is a coincidence.
\item[$H_D$ (design).] Gillogly's hypothesis. The keyword (or the keyword and ending together) was chosen, with the
help of a dictionary search, so that dropping the final \ct{X} yields a second credible plaintext.
\end{description}
The observation is $O$: the misaligned ending passes the English criterion. We write $q = P(O\mid H_C)$ and take
$P(O\mid H_D)=1$, the most favourable case for design. Every factor below is a likelihood ratio
$\Lambda = P(\text{datum}\mid H_D)/P(\text{datum}\mid H_C)$; the factors multiply.

\subsection{The coincidence itself}
From E2, $q=\pEtwoCtwo$ for a lexical reading as good as \ct{ID BY ROWS} and $q=\pEtwoCfive$ for a grammatical one.
The first factor is therefore $\Lambda_O = 1/q$, or \LRCtwo{} (C2) and \LRCfive{} (C5). The E3 and E5 estimates for
other keys, and the E4 average over omission points, agree with these to within a factor of about three. On this
point Gillogly was right. Under any of our models, a grammatical second reading arises by chance about once in
$10^5$ cases, and only because the omission fell within a dozen letters of the end.

\subsection{``Fairly close to the beginning of the dictionary''}
Gillogly's second argument is that ABSCISSA's early alphabetical position points to a search that began at \ct{A}.
E5 confirms the premise in the strongest form: ABSCISSA is the first hit in Webster's Second under every calibrated
criterion and the \emph{only} grammatical hit. But the evidential weight of this fact is close to nil. Under $H_C$ the
key is fixed by its meaning, and the probability that none of the 479 alphabetically earlier web2 words would also
have produced a hit is $(1-q_k)^{479}$, where $q_k$ is the per-key hit rate. That probability is $0.88$ for C2
($q_k\approx2.6\times10^{-4}$) and $0.994$ for C5 ($q_k\approx\dwylCfiveRate$, the dwyl rate excluding ABSCISSA).
Under a first-hit search it is 1. So $\Lambda_{\text{rank}}\le 1.14$. Uniqueness adds nothing either: if a hit is as
rare as $10^{-5}$ per key, any hit at all is likely to be the only one in a 227k-word list. The early position
matters for feasibility, not for evidence: a search starting at \ct{A} would have stopped after 480 trial keys.

\subsection{The thematic aptness of ABSCISSA}
Gillogly's argument leaves out one consideration that cuts the other way. ABSCISSA is a remarkably apt keyword for K2,
whose plaintext culminates in a latitude and longitude: the abscissa is the $x$-coordinate of a point. (That the
dropped plaintext letter is itself an \ct{X} is a pleasing irony, but we give it no weight.) Under $H_C$ the keyword
was chosen for its meaning, so $P(\text{apt}\mid H_C)\approx1$. Under $H_D$ the search offers the designer $H$
candidate keys, and at least one of them is this apt only with probability $\min(1, H\tau)$, where $\tau$ is the
fraction of dictionary words that would be as fitting a keyword for this message. For grammatical readings there is
exactly one candidate in Webster's Second ($H=1$). Taking $\tau$ between $10^{-3}$ and $10^{-2}$ (about 230 to 2{,}300
web2 words as apt as ABSCISSA, a generous allowance) gives
\[
\Lambda_O\,\Lambda_{\text{theme}} = \frac{\min(1,H\tau)}{q}\ \approx\ \LRCfiveTauThree\ \text{to}\ \LRCfiveTauTwo
\quad\text{(C5)}.
\]
The same order follows if the designer searched only a list of thematic words. Such a search succeeds with probability
about $N_{\text{theme}}\,q \approx 0.002$--$0.02$, so a designer who tried it would almost certainly have come away
empty-handed, and the likelihood ratio is again about $N_{\text{theme}}$.

\subsection{Priors and the remaining evidence}
Table~\ref{tab:bayes} converts these likelihood ratios into posterior probabilities over a range of prior odds. What
prior is reasonable? Three considerations weigh against design before any calculation.
\begin{itemize}
\item \emph{Testimony.} Sanborn has consistently described the omission as aesthetic and the readable result as
chance \citep{KryptosGroup2006,Block2006NPR}. He reported that he assumed the misaligned text would be gibberish and
had taken \ct{ID BY ROWS} for solvers' jargon \citep{NSA_KryptosSummary}.
\item \emph{Who would have done it?} Sanborn has said that he modified Scheidt's systems and developed his own, and
that he ``didn't want him to be able to decipher what's going on'' \citep{Zetter2005Questions}. A keyword engineered for a double reading of the
\emph{last} eight letters requires the designer to know the ending. That points to Sanborn, not Scheidt, or to a
collaboration closer than either has described.
\item \emph{Selection.} The K2 ending attracted attention because it was surprising. \emph{Kryptos} offers many
features that could have looked equally surprising, among them the misspellings in K1--K3, the K4 cribs and coincidences
in the ciphertext layout \citep{Dunin_KryptosTimeline}. A coincidence selected after the fact from $M$ such
opportunities deserves a likelihood ratio smaller by a factor of up to $M$.
\end{itemize}
Two considerations are neutral. The worksheets show hand encipherment, which is equally expected under both
hypotheses (Section~\ref{sec:worksheets}). Feasibility is no obstacle: our search of all 227{,}485 web2 keys takes
seconds, and on a late-1980s personal computer it would have taken minutes. Computing resources would have been readily available
to a former chairman of the CIA's Cryptographic Center.

\begin{table}[t]
\centering
\caption{Likelihood ratios $\Lambda$ for design ($H_D$) against chance ($H_C$) and the resulting posterior
probability of design, for a range of prior odds. $H$ is the number of keys a web2 search would offer the designer and
$\tau$ the assumed fraction of keywords as thematically apt as ABSCISSA; rows marked ``--'' ignore theme.}
\label{tab:bayes}
\small
\begin{tabular}{lrrrrrrrr}
\toprule
Criterion & $P(O\mid H_C)$ & $H$ & $\tau$ & $\Lambda$ & \multicolumn{4}{c}{$P(H_D\mid\text{data})$ at prior odds}\\
 & & & & & $10^{-1}$ & $10^{-2}$ & $10^{-3}$ & $10^{-4}$\\
\midrule
C2 & \ensuremath{1.2\times10^{-4}} & 59 & -- & \ensuremath{8.1\times10^{3}} & 0.999 & 0.988 & 0.890 & 0.448 \\
C2 & \ensuremath{1.2\times10^{-4}} & 59 & \ensuremath{0.01} & \ensuremath{4.8\times10^{3}} & 0.998 & 0.980 & 0.827 & 0.324 \\
C2 & \ensuremath{1.2\times10^{-4}} & 59 & \ensuremath{1\times10^{-3}} & \ensuremath{4.8\times10^{2}} & 0.980 & 0.827 & 0.324 & 0.046 \\
C5 & \ensuremath{8.2\times10^{-6}} & 1 & -- & \ensuremath{1.2\times10^{5}} & 1.000 & 0.999 & 0.992 & 0.924 \\
C5 & \ensuremath{8.2\times10^{-6}} & 1 & \ensuremath{0.01} & \ensuremath{1.2\times10^{3}} & 0.992 & 0.924 & 0.549 & 0.109 \\
C5 & \ensuremath{8.2\times10^{-6}} & 1 & \ensuremath{1\times10^{-3}} & \ensuremath{1.2\times10^{2}} & 0.924 & 0.549 & 0.109 & 0.012 \\
\bottomrule
\end{tabular}
\end{table}

\subsection{Two of three ciphers}\label{sec:combined}
Sanborn has three polyalphabetic ciphers with published solutions: K1, K2 and the model. Two of them have a ciphertext
letter missing near the end, and in both the engraved, defective text yields a second English reading. K1 has neither a missing letter nor a
second reading: in a separate scan of every wrong PALIMPSEST phase, no tail of six or more letters read as English.
If the two readings were designed, they would point to a habit, and a habit is better evidence than a single
instance. We therefore treat the two observations together.

\paragraph{Chance.} Write $q_{\text{K2}}$ for the probability of a K2-type reading (same key, from E2) and
$q_{\text{PK}}$ for that of a model-type reading (simple second key, from E7). Under chance the two readings are
independent. Since either kind would have counted in either cipher, the probability that a given cipher shows one is
$p=q_{\text{K2}}+q_{\text{PK}}$. Conditional on the two omissions, which E6 and Sanborn's testimony attribute to layout,
both readings arise with probability $p^2$. Without that conditioning, and allowing any two of the three ciphers to
show a reading, the probability is $P_{\ge2}=1-(1-p)^3-3p(1-p)^2\approx 3p^2$. This last version gives chance a slight
extra advantage, because it treats K1 as if it too had a near-end omission.

\paragraph{Design.} Under $H_D$ Sanborn (or Scheidt) deliberately built such readings into his ciphers. We take
$P(\text{obs}\mid H_D)$ either as 1 (generous) or as the probability that at least two of three ciphers carry a
layer when each does so independently with probability $r=2/3$, the value that best fits two of three. Two further
factors from the individual analyses carry over. For K2 there is the thematic factor $\min(1,H\tau)$ of the earlier
part of this section. For the model, $\rho$ is the probability that a designer would hide a message with a key as
irregular as \ct{RRRRRRGVGGGGGGW}: 1 in the generous case and $0.1$ in the sceptical one.

\paragraph{Result.} Table~\ref{tab:joint} gives the joint likelihood ratio and the posterior probability of design,
first for a central case and then varying one assumption at a time. In the central case (K2 by C5 with
$\tau=10^{-2}$; the model's reading with RUG run letters, all key forms of no greater complexity, eight window starts
and the calibrated null; $r=2/3$) the chance probability that two of the three ciphers show such a reading is
$P_{\ge2}=\pkPtwocentral$. The joint likelihood ratio is \pkJointLRcentral. With a sceptical prior of $10^{-3}$ this
gives a posterior probability of design of \pkJointPostcentral, against 0.1--0.5 for K2 alone. Most single changes
leave the conclusion in place. With the upper calibration the ratio is \pkJointLRupcal; with a design-mechanism penalty
$\rho=0.1$ it is \pkJointLRrho.

One assumption decides the matter: the set of letters allowed in the key's runs. If, as in the search that found it,
the runs are made of the cipher's own key letters, the model's reading is rare (\pkQcentral) and it multiplies the
evidence from K2. If a searcher could have run any of the 26 letters, a reading this good turns up by chance in about
\pkQanyletters{} of misaligned tails. The joint likelihood ratio then falls to \pkJointLRanyletters, and the model adds
nothing to K2. With every sceptical choice at once, the ratio is \pkJointLRsceptical, which favours chance.

\paragraph{Assessment of the joint evidence.} Taken at face value, the model's reading makes design of these
second readings more probable than chance. The case rests on three things: the reading's quality (three correctly
spelt words, 15 letters at $-0.75$ per letter against $-1.35$ for \ct{ID BY ROWS}), the simplicity of a key built from
the cipher's own letters, and its echo of K2. Three qualifications weigh against it.
\begin{itemize}
\item \emph{How it was found.} The K2 reading was noticed independently by many solvers. It uses the cipher's own key
and needs no choices. The model's reading was found by one searcher who, prompted by K2, tried keys until words
appeared. Our key classes reproduce that search as closely as we can, but every post-hoc choice they do not capture
would make chance more likely, and the choice of run letters alone moves the ratio by nearly five orders of magnitude.
\item \emph{Mechanism.} Under $H_D$ a designer can engineer the K2 effect by choosing a keyword. Nothing known about
Sanborn's methods explains a second message under a key with two arbitrary exceptions that breaks off at \ct{WE}.
\item \emph{Source of the words.} \ct{SECOND} comes from the padding, a restart of \ct{ETRANS} that reads as
\ct{SECOND} under a run of \ct{G} wherever it occurs in the message. A designer would have had to choose both the
plaintext of the padding and the omission. That is possible, but it is a more elaborate plan than the K2 hypothesis
requires.
\end{itemize}
These qualifications widen the uncertainty but do not reverse the central result. The control of
Section~\ref{sec:control} also argues against the first of them: the same search applied to K1 and K2 finds nothing
comparable. \textbf{We conclude that design is the more probable explanation of the two second readings}
(posterior \pkJointPostcentral{} at prior odds $10^{-3}$). This verdict rests on judging the model's reading against
keys built from the cipher's own letters. A reader who rejects that restriction should conclude that the question is
undecided rather than that chance is favoured. Without a mechanism or a document, a hidden \ct{TWENTY SECONDS WEST} in
the model remains an inference.

\begin{table}[t]
\centering
\caption{Joint assessment of the K2 and model readings. $q$: chance probabilities of each reading; $\Lambda_{\text{K2}}$,
$\Lambda_{\text{PK}}$: individual likelihood ratios including the thematic factor (K2) and the design-mechanism factor
$\rho$ (model); $P_{\ge2}$: chance probability that at least two of K1, K2 and the model show such a reading;
$\Lambda_{\text{joint}}$: likelihood ratio for design of both. Generous: C2 for K2 without theme; exact key class
$\KC_{\text{RUG}}$, one window and theme counted for the model; $P(\text{obs}\mid H_D)=1$. Central: K2 with $\tau=10^{-2}$;
$\KC_{\text{RUG}}$ with all key forms of no greater complexity and eight window starts; $r=2/3$. Sceptical: K2 C5 with
$\tau=10^{-3}$; any run letters ($\KC_{26}$) and $\rho=0.1$.}
\label{tab:joint}
\scriptsize
\resizebox{\textwidth}{!}{\begin{tabular}{lrrrrrrrrrr}
\toprule
Scenario & $q_{\text{K2}}$ & $q_{\text{PK}}$ & $\Lambda_{\text{K2}}$ & $\Lambda_{\text{PK}}$ & $P_{\ge2}$ & $\Lambda_{\text{joint}}$ & \multicolumn{4}{c}{$P(H_D\mid\text{data})$ at prior odds}\\
 & & & & & & & $10^{-1}$ & $10^{-2}$ & $10^{-3}$ & $10^{-4}$\\
\midrule
generous & \ensuremath{1.2\times10^{-4}} & \ensuremath{8.1\times10^{-7}} & \ensuremath{8\times10^{3}} & \ensuremath{1\times10^{6}} & \ensuremath{4.6\times10^{-8}} & \ensuremath{2\times10^{7}} & 1.000 & 1.000 & 1.000 & 1.000 \\
\addlinespace
central & \ensuremath{8.2\times10^{-6}} & \ensuremath{2.0\times10^{-4}} & \ensuremath{1\times10^{3}} & \ensuremath{5\times10^{3}} & \ensuremath{1.3\times10^{-7}} & \ensuremath{6\times10^{4}} & 1.000 & 0.998 & 0.983 & 0.856 \\
\addlinespace
central, K2 by C2 & \ensuremath{1.2\times10^{-4}} & \ensuremath{2.0\times10^{-4}} & \ensuremath{5\times10^{3}} & \ensuremath{5\times10^{3}} & \ensuremath{3.1\times10^{-7}} & \ensuremath{1\times10^{6}} & 1.000 & 1.000 & 0.999 & 0.993 \\
theme counted ($\tau_K$) & \ensuremath{8.2\times10^{-6}} & \ensuremath{7.0\times10^{-6}} & \ensuremath{1\times10^{3}} & \ensuremath{1\times10^{5}} & \ensuremath{7.0\times10^{-10}} & \ensuremath{1\times10^{7}} & 1.000 & 1.000 & 1.000 & 0.999 \\
upper calibration & \ensuremath{8.2\times10^{-6}} & \ensuremath{4.3\times10^{-4}} & \ensuremath{1\times10^{3}} & \ensuremath{2\times10^{3}} & \ensuremath{5.7\times10^{-7}} & \ensuremath{1\times10^{4}} & 0.999 & 0.992 & 0.929 & 0.566 \\
K2 $\tau=10^{-3}$ & \ensuremath{8.2\times10^{-6}} & \ensuremath{2.0\times10^{-4}} & \ensuremath{1\times10^{2}} & \ensuremath{5\times10^{3}} & \ensuremath{1.3\times10^{-7}} & \ensuremath{6\times10^{3}} & 0.998 & 0.983 & 0.856 & 0.372 \\
$\rho=0.1$ & \ensuremath{8.2\times10^{-6}} & \ensuremath{2.0\times10^{-4}} & \ensuremath{1\times10^{3}} & \ensuremath{5\times10^{2}} & \ensuremath{1.3\times10^{-7}} & \ensuremath{6\times10^{3}} & 0.998 & 0.983 & 0.856 & 0.372 \\
any run letters ($\KC_{26}$) & \ensuremath{8.2\times10^{-6}} & \ensuremath{0.047} & \ensuremath{1\times10^{3}} & \ensuremath{2\times10^{1}} & \ensuremath{6.5\times10^{-3}} & \ensuremath{1} & 0.102 & 0.011 & 0.001 & $<0.001$ \\
\addlinespace
sceptical & \ensuremath{8.2\times10^{-6}} & \ensuremath{0.10} & \ensuremath{1\times10^{2}} & \ensuremath{1.0} & \ensuremath{0.030} & \ensuremath{3\times10^{-3}} & $<0.001$ & $<0.001$ & $<0.001$ & $<0.001$ \\
\bottomrule
\end{tabular}
}%
\end{table}

\subsection{Assessment}
If the coincidence alone is considered, Gillogly's intuition is borne out: a grammatical second reading has chance
probability of order $10^{-5}$. With any prior odds above about $10^{-5}$, the coincidence would by itself make design
the better explanation. But the coincidence does not come alone. Allowing for the keyword's thematic aptness, the
likelihood ratio falls to $10^2$--$10^3$. For a sceptical prior of $10^{-3}$, justified by direct testimony and the
need for a deliberately misleading 2006 account, the posterior probability of design is about 0.1--0.5 before any
allowance for post-hoc selection, and less after it. For K2 \emph{alone}, therefore, both readings of the evidence remain
defensible. The observation is genuinely unusual, and a dictionary search would have found exactly ABSCISSA. But the
numbers for K2 alone cannot overturn a sceptical prior, and the alphabetical argument contributes nothing. The
\emph{Kryptos} model changes this (Section~\ref{sec:combined}). Its \ct{TWENTY SECONDS WE} reading, judged against keys
built from the cipher's own letters, has no counterpart in K1 or K2. With it, the two ciphers together favour design
even under a sceptical prior. \textbf{Our overall verdict is that the alternative endings are more probably by design
than by chance}, with the qualification that if any run letters are allowed, the model adds nothing and the question is
undecided. The decisive evidence, if it exists, is
documentary: notes on how ABSCISSA was chosen, and on how the model's text and padding were composed, which may
survive in Sanborn's archive.

\section{Threats to validity}\label{sec:validity}

\paragraph{Definition of English.} Every probability above is conditional on a definition of ``English''. We reduced
the arbitrariness by calibrating every criterion on \ct{IDBYROWS} itself and by reporting five criteria. These span
two orders of magnitude, from $P(\mathrm{C2}\wedge\mathrm{C4})\approx5\times10^{-5}$ down to
$P(\mathrm{C5})\approx8\times10^{-6}$, and the conclusions of Section~\ref{sec:design} hold across that range. The
word frequencies come from web text, in which \ct{ID} is inflated by technical usage (rank 621). The book-derived C4
criterion does not depend on them; it is more permissive (about ten times the C2 rate), but its ordering of
conditions is the same.

\paragraph{The raters.} The C5 ratings were made by three instances of a large language model, not by human judges.
All three were given the same rubric; the third was additionally told to be conservative. The design mitigates this:
the raters were blind, the order was shuffled, hidden controls were scored as intended, and the raters agreed exactly
on \agreeCfive\% of items. Still, C5 should be repeated with human raters. Because only two E2 strings passed, the C5
estimate rests on few events (95\% interval \pEtwoCfiveCI).

\paragraph{The null corpora.} \ct{big.txt}, the King James Bible and Carter's text differ widely in register yet give
rates within a factor of two. Ending-like text (instructions, captions) may be terser than running prose. Because
\ct{LAYER TWO} is itself terse, the word-aligned windows used here are the closer match.

\paragraph{Post-hoc selection and protocol deviations.} The hypothesis under test was formed after the observation,
which is unavoidable for a historical coincidence; the multiplicity correction of Section~\ref{sec:design} is
qualitative. The K2 protocol was amended six times, each amendment recorded with its timing and reason in the
supplementary \ct{PROTOCOL.md}; the model protocol was amended twice more (amendments~7 and~8, below). Two amendments preceded every experiment (data sources; lexicon filter). Four followed
sight of some results: the addition of C5 after a small E1 pilot, the exclusion of degenerate keys from E5, the
extension of C5 to the E5 endings, and the replacement of E4's over-lenient criterion. None of them changes the primary
E2 lexical estimate. C5 is the most consequential, and it was specified before any E2 result was seen.

\paragraph{The model.} The model's ciphertext rests on one transcription, partly checked against a second and against
a photograph that cannot resolve single letters \citep{Blake2026Model}. A misread letter in the last 15 would change
Melichar's reading. The 1988 date and Sanborn's authorship rest on Scheidt's account as reported by Schmeh. The
reading was reported to us privately, about ten years after it was found, and the searcher kept no notes of the keys he
tried \citep{Melichar2026}. Our key classes are therefore a reconstruction. We report the most important freedom, the
run letters, as a separate case rather than averaging over it. The analytic bound assumes uniform ciphertext and had to
be calibrated against a realistic null (PROTOCOL amendment~7). The calibration factor rests on a few events at strict
thresholds, so we also report its upper 95\% limit. The theme fractions were defined after the observation and are used
only for sensitivity. The K1/K2 control (E9--E11, amendment~8) was added after the joint result had been seen. It
widens the key class to three runs, and its scan of window starts across the K2 text was not completed; we report it as
exploratory support for the verdict, not as part of the pre-registered estimate.

\paragraph{Transcription.} We use the corrected 370-letter K2 and Sanborn's own correction. Other known
transcription questions in K2, such as the misspelling \ct{UNDERGRUUND}, lie far from the ending and cannot affect the
eight letters studied here.

\section{Implications for K4}\label{sec:k4}

Gillogly asked whether a decrypted K4 might also reward ``adding a letter like the X of K2''
\citep{Gillogly2013Response}. Our results show what such a test would require. A deliberate double reading produced by
dropping a single letter can be engineered at the end of a message, where the misaligned tail is short. For a
periodic key the chance of an English tail falls to about $10^{-4}$ at ten letters, and no tail longer than eleven
letters passed in our trials. Under a K2-like system, therefore, a deliberate second layer of this type could only
plausibly occupy the final dozen or so letters. It would be easiest to build with a key that has repeated adjacent
letters, which produce zero shifts (as \ct{SS} and \ct{A}\ldots\ct{A} do in ABSCISSA). The \emph{Kryptos} model suggests a second form such a layer could take: a short
tail readable under a simple key built from the cipher's own key letters. Since K4's
plaintext is now held privately \citep{Basilio2025,RRAuction2025Lot}, these predictions can be tested once it is
published. More generally, the method used here (exact misalignment algebra, calibrated null models and an exhaustive
dictionary scan) applies to any claim that a cipher was built to admit two readings.

\section{Conclusion}\label{sec:conclusion}

\paragraph{Verdict.} \emph{Are the alternative endings by design or by chance?} On the evidence assembled here,
\textbf{design is the more probable explanation.} Taken together, the K2 and model readings give a likelihood ratio of
about \pkJointLRcentral{} for design and a posterior probability of design of \pkJointPostcentral{}, even under
sceptical prior odds of $10^{-3}$. Two limits apply. First, K2 alone does not carry this verdict: by itself it leaves
the probability of design at 0.1--0.5. Second, the verdict depends on judging the model's reading against keys built
from the cipher's own key letters. If any letters are allowed, the model adds nothing and the question is undecided.
Every likelihood ratio for K2 alone favours design ($10^2$ to $10^5$). Only when every sceptical choice is made at
once does the joint ratio favour chance (\pkJointLRsceptical).

\paragraph{Summary of the evidence.} The two endings of K2 arise from one ciphertext read at two adjacent phases of
the keyword ABSCISSA. Two of the eight letters pass through unchanged, because the key repeats a letter at the
misaligned positions, and two more move by a single place in the KRYPTOS alphabet. Calibrated against
\ct{ID BY ROWS}, a chance English reading of that quality has probability about $10^{-4}$ on lexical grounds and about
$10^{-5}$ when grammaticality is required. This bears out Gillogly's judgement that the coincidence is ``extremely
unlikely''. A reverse dictionary attack over Webster's Second finds ABSCISSA as its first and only grammatical
solution. Yet ABSCISSA's alphabetical priority carries no evidential weight, and its aptness for a message about
coordinates is better explained by a keyword chosen for meaning than by a search that happened to return an apt word.
Once this is allowed for, K2 favours design by a likelihood ratio of only $10^2$--$10^3$. The \emph{Kryptos} model of
1988, Sanborn's only other polyalphabetic cipher with a known solution apart from K1, repeats the pattern: one letter
is lost near the end, apparently to fit the panel. Its location is no evidence of design, and it gives no same-key
reading. But the defective tail reads \ct{TWENTY SECONDS WE} under a key of two runs of the key letters R and G with
two exceptions. Calibrated against simulated tails, a reading this good under so simple a key has chance probability
about \pkQcentral{}. The same search applied to K1 and K2 finds nothing comparable. The model's reading lacks a known
design mechanism, and its word \ct{SECOND} comes from the message's padding. These points weaken the case for design
but do not reverse it.

Sanborn's worksheets show that K2 was enciphered by hand. They cannot show whether a computer helped choose its
keyword. The verdict above is statistical. It is open to revision by the documentary record, which could confirm it
or overturn it: notes on how ABSCISSA was chosen and how the model's text was composed may survive in Sanborn's
archive.

\section*{Acknowledgments}
We thank David Oranchak for the photograph of Sanborn's worksheet (Figure~\ref{fig:worksheet}), Klaus Schmeh for the
photograph of the \emph{Kryptos} model (Figure~\ref{fig:prek}), Jim Melichar for sharing his observation of the
\ct{TWENTY SECONDS WE} reading, and Elonka Dunin and the Kryptos Group for maintaining the historical record of the
2006 correction.

\end{document}